\documentclass[a4paper,11pt]{article}
\usepackage{pos}

\title{The polarization of thermal dileptons emitted in high-energy heavy-ion collisions}

\author*[a]{Charles Gale}
\author[a]{Han Gao}
\author[a]{Xiang-Yu Wu}
\author[b]{Greg Jackson}
\author[a]{Sangyong Jeon}

\affiliation[a]{Department of Physics, McGill University\\
  3600 University street, Montreal, Canada}

\affiliation[b]{Department of Physics, University of Helsinki,\\
P.O. Box 64, FI-00014, Helsinki, Finland}

\emailAdd{charles.gale@mcgill.ca}
\emailAdd{han.gao3@mail.mcgill.ca}
\emailAdd{gregory.s.jackson@helsinki.fi}
\emailAdd{sangyong.jeon@mcgill.ca}
\emailAdd{xiangyu.wu2@mail.mcgill.ca}

\abstract{Part of the electromagnetic radiation which appears during the relativistic collisions of nuclei manifests itself as virtual photons which eventually convert into lepton pairs. The importance of next-to-leading order (NLO) corrections in the strong interaction coupling to the computed electromagnetic thermal emission rates is  emphasized.  Considering only partonic sources, the polarization of those dileptons is computed in one of the popular reference frames used in such studies. The angular distribution of the thermal dileptons is affected by the local conditions at emission, and the parameter which contains this information is evaluated as a function of dilepton invariant mass and  transverse momentum.  The extent to which the dilepton yield and polarization distribution reveal conditions prevailing in the early stages of the collision process is discussed.  } 

\FullConference{13th International Conference on Hard and Electromagnetic Probes of High-Energy Nuclear Collisions (HardProbes2026)\\
21-26 June 2026\\
Nashville, Tennessee, USA\\}

\begin{document}
\maketitle

\section{Introduction}
\begin{figure}[hbt]
	\centering
	\vspace*{-0.44cm}
	\includegraphics[width=0.55\textwidth]{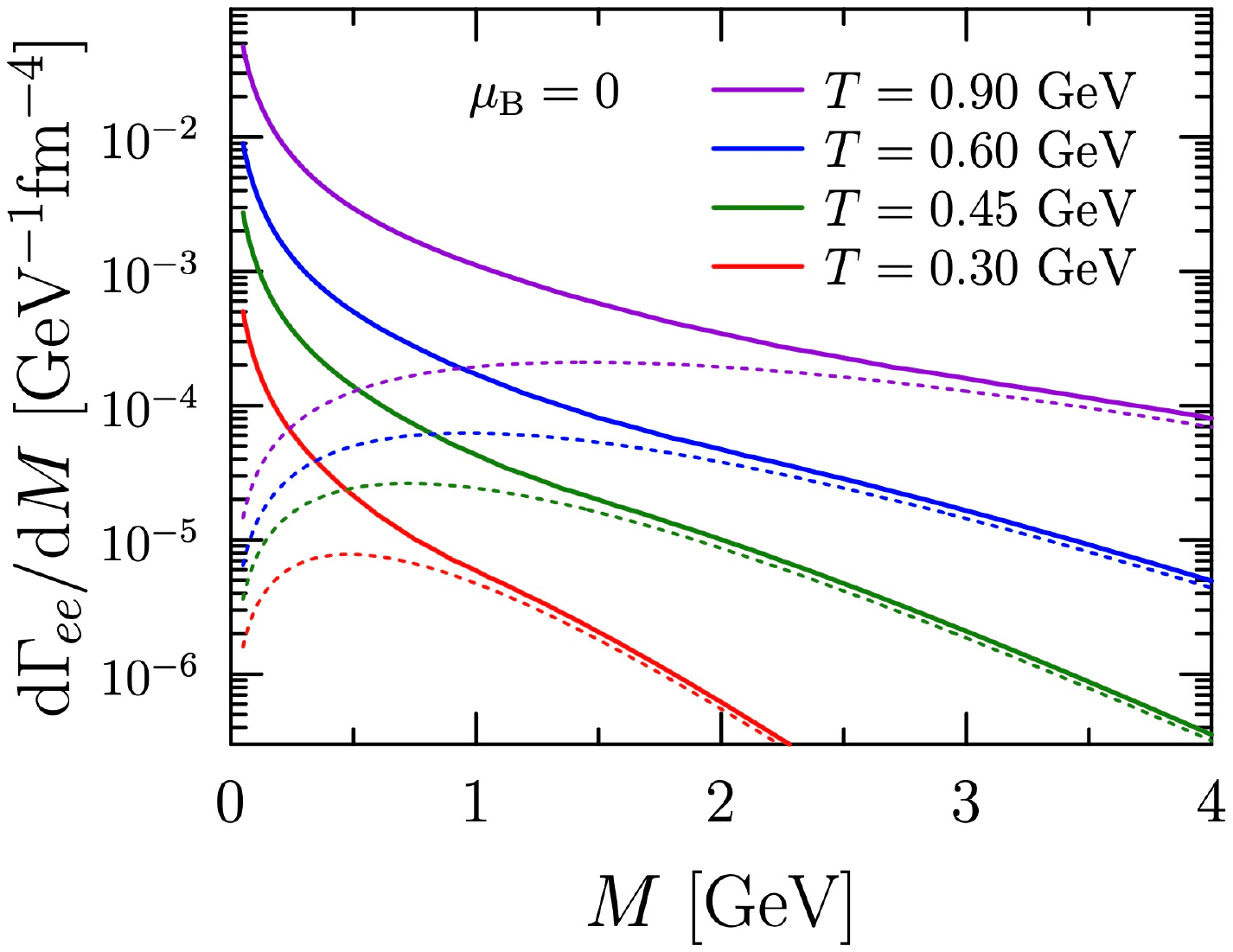}
	\vspace*{-0.5cm}
	\caption{The differential rate for emitting dielectron pairs as a function of their invariant mass,  for different values of the medium temperature. The dotted lines represent the rates evaluated at leading order in the strong coupling, while the solid lines are for those evaluated at NLO, for a medium with vanishing net baryon number. Note that the NLO contributions also include those associated with the Landau-Pomeranchuk-Migdal (LPM) effect  mentioned later in the  text. Figure adapted from Ref. \cite{Churchill:2023zkk}. }
	\label{NLO_spectrum}
\end{figure}

The high energy collisions of hadronic particles will typically produce final states with many strongly interacting species. In addition, electromagnetic radiation will be emitted in the form of real and virtual photons, and a large fraction of those off-shell photons will convert into dileptons. Anticipating a theoretical treatment involving relativistic fluid dynamics which involves a large collection of cells each flowing with their own fluid velocity, the differential emission rate $d \Gamma_{\ell \bar \ell}$ of  lepton pairs with 4-momentum $K^\mu = (\omega, \bf k)$, radiating from a cell flowing with  $u^\mu = (\gamma, \gamma {\bf u})$  can be written as \cite{Kapusta:2006pm,Gao:2026vxs}
\begin{eqnarray}
\frac{d \Gamma_{\ell \bar \ell}}{d^4 K} = \frac{\alpha_{\rm em}^2}{3 \pi^2} \frac{C_{\rm em}}{K^2} B\left(\frac{m_\ell^2}{K^2}\right) \rho_{\rm V} f_{\rm B}(u\cdot K) \ ,
\end{eqnarray}
where $\alpha_{\rm em}$ is the electromagnetic fine structure constant, $m_\ell$ is the lepton rest mass, $f_{\rm B} $ is the Bose-Einstein distribution function, and $\rho_{\rm V}$ is the trace of the spectral density $\rho^{\mu \nu}$. Concerning the latter, an important lesson is that the low invariant mass dilepton distribution radiated from a partonic medium at finite temperature\footnote{Only results of calculations involving a partonic medium are discussed here.} is extremely sensitive to quantum corrections appearing at next-to-leading-order (NLO) in the strong coupling constant \cite{Churchill:2023zkk}. This is clearly seen in Fig. \ref{NLO_spectrum}. This was known from earlier calculations \cite{Braaten:1990wp,Wong:1991be}, but the inclusion of processes evaluated at LO+NLO are clearly important to data analyses of dilepton production with $M =\sqrt{ K^\mu K_\mu} \lesssim m_{J/\psi}$. 

\section{Thermal lepton pairs: yield and polarization}
\begin{figure}[htb]
	\centering
	\vspace*{0.cm}
	\includegraphics[width=0.55\textwidth]{ 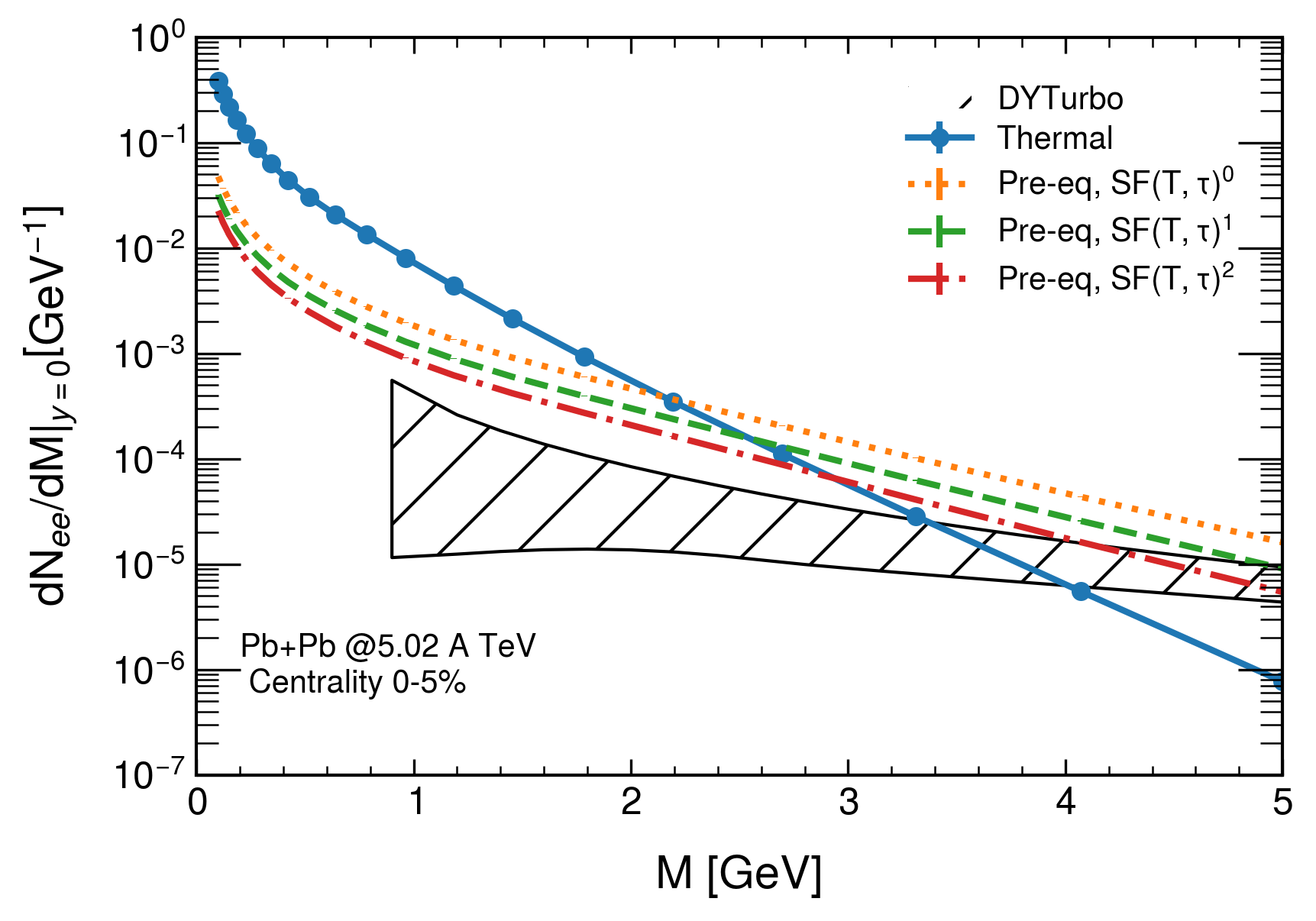}
	\vspace*{-.5cm}
	\caption{The lepton pair spectrum as a function of dilepton invariant mass. Shown are the thermal, pre-equilibrium, and Drell-Yan contributions; see main text for details. Figure from Ref.  \cite{Wu:2024pba}.}
	\label{Dilept_spect}
\end{figure}

However, in the case of lepton pair production during the relativistic collision of heavy-ions, the evolution of the colliding system is modeled dynamically and the lepton pair production rates need to be integrated over the entire spacetime history. We  report results obtained for collisions performed at LHC energies: Pb+Pb at 5.02 $A$TeV. Note that it is imperative that the dynamical modeling and the hadronic observables be compatible; the fluid dynamical approach used here adopts elements and parameters established in Ref. \cite{Wu:2024pba}. The very initial stage is simulated with IP-Glasma \cite{Gale:2012rq} which feeds a pre-hydrodynamic phase evolved with K{\o}MP{\o}ST \cite{Kurkela:2018vqr}. The fluid dynamical stage relies on MUSIC \cite{Gale:2013da}, and the very final moments of the evolution proceed with UrQMD \cite{Bass:1998ca}. Once charged particle measurements and calculations are made compatible, one may ask about the predictions for electromagnetic radiation using the multicomponent framework. The dilepton spectrum and elliptic flow obtained after integrating the emission rate over the spacetime evolution are computed \cite{Wu:2024pba}, and the dilepton distribution is reproduced in Fig. \ref{Dilept_spect}. The figure shows the dilepton spectrum generated during the hydrodynamics phase (``thermal''), and during the pre-equilibrium phase (``pre-eq''). The different curves there report on different possible treatments of the parton chemical equilibrium \cite{Wu:2024pba}. The hatched area is the Drell-Yan spectrum owing to primordial nucleon-nucleon collisions, and calculated at NLO \cite{Camarda:2019zyx}. The band reflects the uncertainty associated with popular choices of the scales inherent to perturbative QCD calculations. The message emerging from this calculation is that dielectron pairs associated with the pre-equilibrium era should be visible in the intermediate mass region ($M$ $\approx$ 3 GeV) and measurable \cite{Wu:2024pba,Coquet:2021lca}. 

\begin{figure}[htb]
\centering
\vspace*{-1.2cm}
\includegraphics[width=0.55\textwidth]{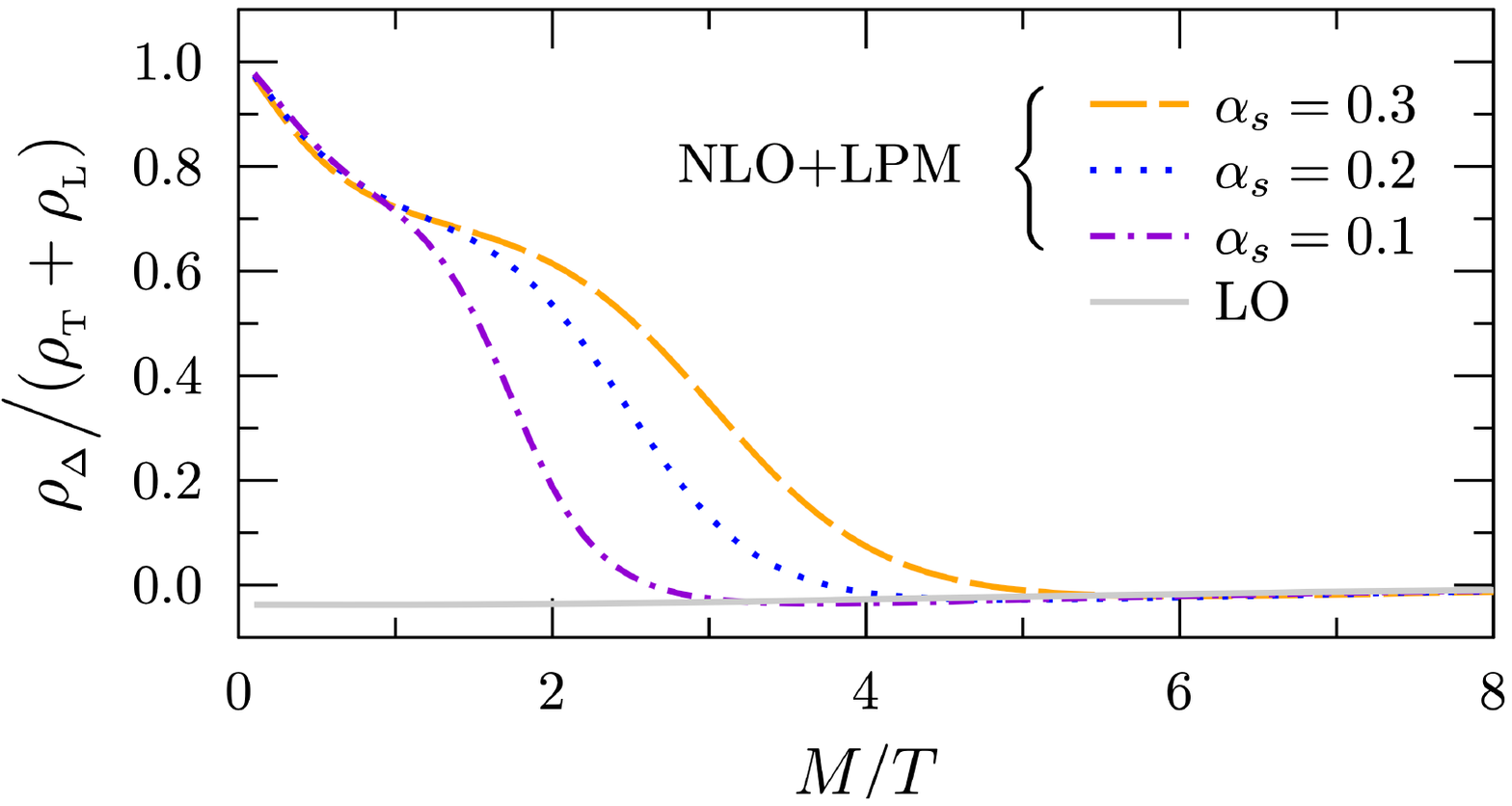}
\vspace*{-.5cm}
\caption{The polarization coefficient $\lambda_\theta$ evaluated at LO and NLO with LPM contribution, as a function of the invariant mass scaled with temperature, $M/T$. Note that $\rho_\Delta = \rho_{\rm T} - \rho_{\rm L}$.   Also shown are NLO results with different values of the strong coupling $\alpha_s$. Figure adapted from Ref.  \cite{Wu:2024vyc}.}
\label{Static_lambda}
\end{figure}

The dilepton polarization is expressed  through the lepton angular distribution. Concretely, the polarization coefficients are defined in the rest frame of the virtual photon which converted into the lepton pair. Quite generally, 
\begin{eqnarray}
	\frac{d N_{\ell \bar \ell}}{d^4 K d \Omega_\ell}& =& {\cal N} \left( 1 + \lambda_\theta \cos^2 \theta_\ell + \lambda_\phi \sin^2 \theta_\ell \cos 2 \phi_\ell  +\lambda_{\theta \phi} \sin 2 \theta_\ell \cos \phi_\ell    \nonumber \right. \\
	&+& \left.  \lambda_\phi^\bot \sin^2 \theta_\ell \sin 2 \phi_\ell +\lambda_{\theta \phi}^\bot \sin 2 \theta_\ell \sin \phi_\ell \right) 
\end{eqnarray}
In the rest frame of the virtual photon, the polar and azimuth angular variables $\left\{ \theta, \phi\right\}$ need a set of axes to be completely specified. Two popular choices define the helicity frame (HX) and the Collins-Soper frame (CS) \cite{Collins:1977iv}.  One obtains after some manipulation the polarization coefficient $\lambda_\theta$ for a single fluid cell at rest, and at  temperature $T$: $\left.	\lambda_\theta^{\rm HX}\right|_{{\bf u}=0} = (\rho_{\rm T} - \rho_{\rm L})/(\rho_{\rm T} + \rho_{\rm L})$ in the limit $m_\ell \approx 0$, with the transverse and longitudinal coefficients of the spectral density $\rho_{\rm T}$ and $\rho_{\rm L}$ defined in \cite{Wu:2024vyc}. A plot of this as a function of the scaled invariant mass variable $M/T$ appears in Fig. \ref{Static_lambda}, where the three-momentum entering in the evaluation of the spectral functions is $k = k_{\rm avg} (M)$ \cite{Wu:2024vyc}. The plots again reveal the striking differences between LO and NLO with LPM contribution \cite{Churchill:2023zkk}). In the limit of vanishing invariant mass, the result should reflect the physics of real photons: those are purely transverse,  and thus $\lim_{M \to 0} \lambda_\theta = 1$. The NLO result follows this, but the LO has the wrong magnitude and the wrong sign: there is no phase space there to produce a real photon.  
The figure also shows the value of $\lambda_\theta$ evaluated at several values of the strong coupling constant $\alpha_s$, which illustrates  the potential sensitivity of polarization measurements to high order QCD corrections in general . 

\begin{figure}[htb]
	\centering
	\vspace*{-.5cm}
	\includegraphics[width=0.4\textwidth]{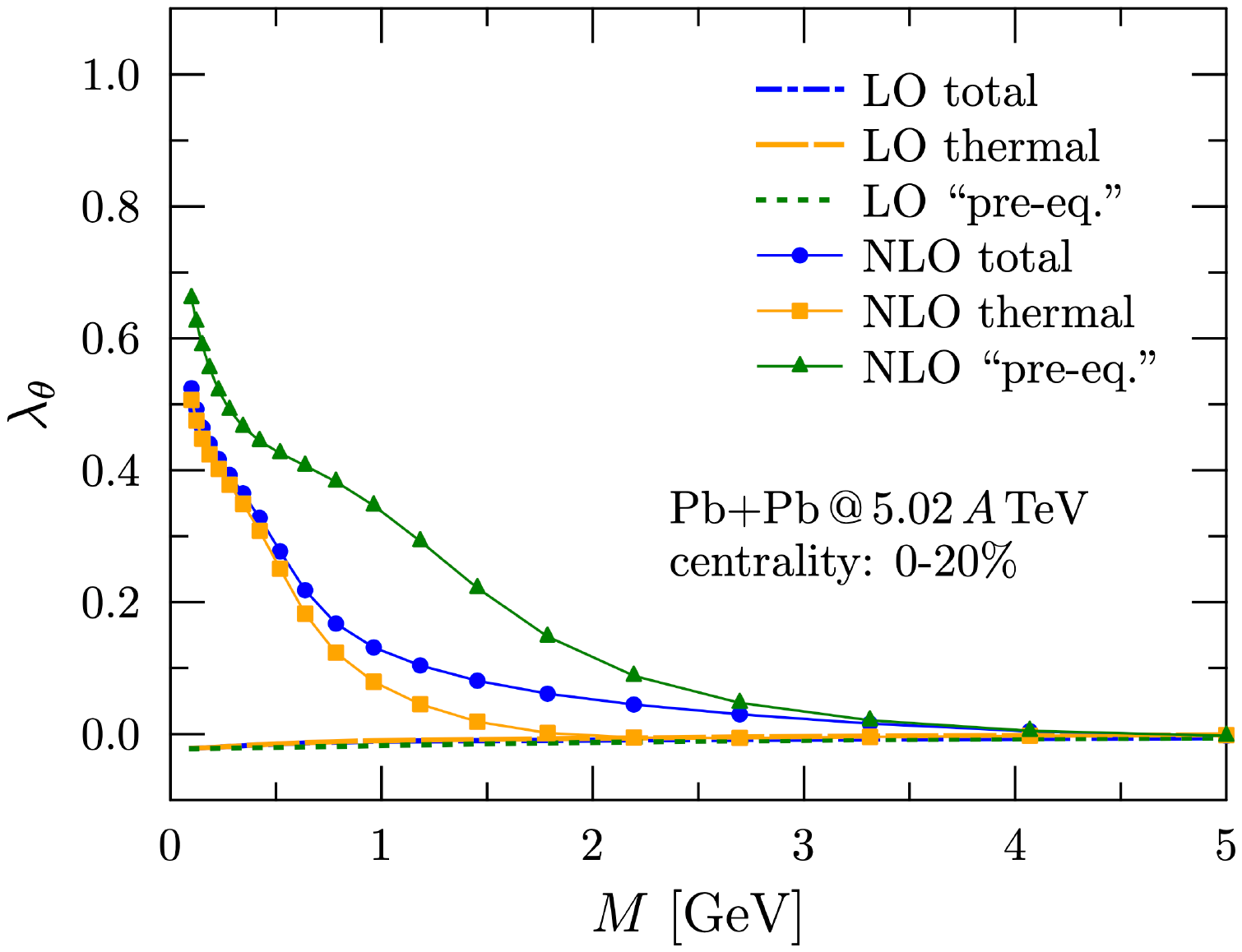}
	\includegraphics[width=0.4\textwidth]{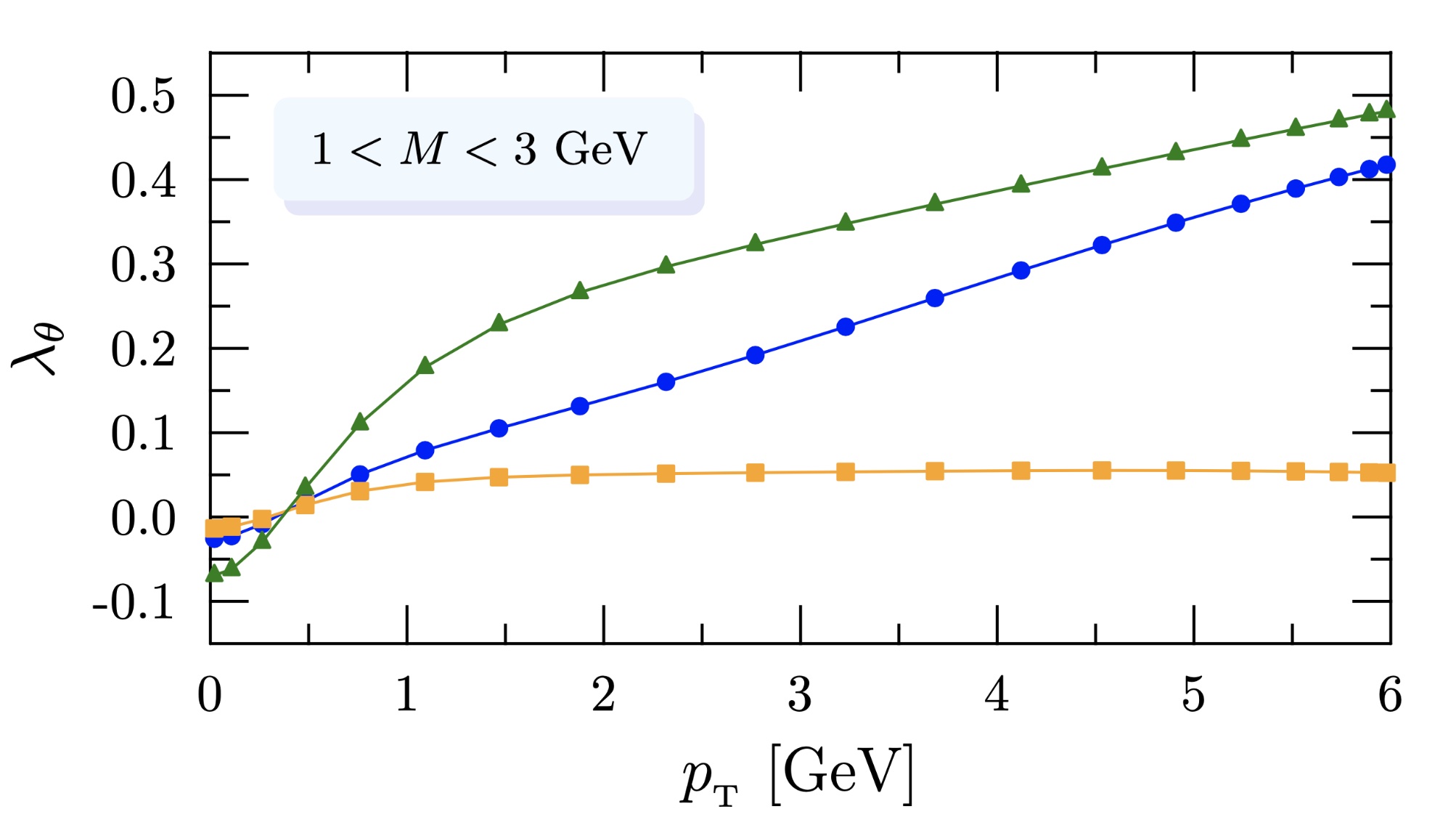}
	\vspace*{-.2cm}
	\caption{(Left panel) The polarization coefficient $\lambda_\theta$ evaluated at LO and NLO (with LPM contribution) as a function of the invariant mass, after integration over the spacetime evolution. (Right panel) The same polarization coefficient, but as a function of transverse momentum $p_{\rm T}$ in an invariant mass window. See main text for details; figure adapted from \cite{Wu:2024vyc}.}
	\label{Dynamic_lambda}
\end{figure}

After integration over the entire time evolution of the colliding system, the polarization coefficient $\lambda_\theta$ is shown in Fig. \ref{Dynamic_lambda} as a function of dilepton invariant mass (left panel), and in a specific invariant mass windows as a function of the lepton pair transverse momentum (right panel). The polarization coefficient $\lambda_\theta (M)$ shows sensitivity to the pre-equilibrium phase, but this sensitivity  is substancially increased when one considers the more differential polarization measure on the right panel of Fig. \ref{Dynamic_lambda}, especially in the intermediate mass region. 
\section{Conclusion}
The measurement of lepton pairs in the mass region $M \gtrsim m_\phi$  and their polarization -- as reflected in the angular distribution of the participating leptons -- is a sensitive probe of the pre-equilibrium era in high-energy heavy-ion collisions. Clearly, this observable has great potential and deserves  attention. 
\acknowledgments
This work was supported in part by the Natural Sciences and Engineering Research Council of Canada [SAPIN-2026-00047, SAPIN-2024-00026], and in part by l'Agence Nationale de la Recherche (France) [ANR-22-CE31-
0018 (AUTOTHERM)]. 

\bibliographystyle{JHEP}
\bibliography{HP_Gale.bib}



\end{document}